\documentclass[journal]{IEEEtran}
\usepackage{amsmath,amssymb}
\usepackage[T1]{fontenc}
\usepackage{graphicx}
\usepackage{array,booktabs}
\usepackage{url}
\usepackage{textcomp}
\usepackage[hidelinks]{hyperref}

\renewcommand{\thetable}{\arabic{table}}
\usepackage{newunicodechar}
\newunicodechar{×}{\ensuremath{\times}}
\newunicodechar{−}{\ensuremath{-}}
\newunicodechar{°}{\textdegree}
\newunicodechar{≈}{\ensuremath{\approx}}
\begin{document}
\hypersetup{pdftitle={Resource Adequacy with Renewables and Storage—Part III: Long Renewable Droughts and a Two-Part Capacity Credit for Storage},pdfauthor={Philip Q. Hanser},pdfkeywords={resource adequacy, energy storage, capacity accreditation}}
\title{Resource Adequacy with Renewables and Storage---Part III: Long Renewable Droughts and a Two-Part Capacity Credit for Storage}
\author{Philip~Q.~Hanser,~\IEEEmembership{Life~Member,~IEEE}\thanks{P.~Q. Hanser is a Principal Emeritus of The Brattle Group, Boston, MA 02108 USA (e-mail: Philip.Hanser@affiliate.brattle.com). The views expressed are the author's own and do not represent the positions of The Brattle Group or of any client.}}
\maketitle
\begin{abstract}
This paper extends the Spanish record used in Part II of this study from 4 years to the 76 years from 1950 to 2025. Parts I and II show that, with storage, expected energy not served splits exactly into a power-limited term, which the classical capacity-outage convolution computes, and an energy-limited boundary term, which it cannot compute. The boundary term equals the sum of the amounts by which drawdown episodes exceed the energy rating. On the long record, the term persists up to about 40 hours of storage, against 12 hours on the 4-year record, because multi-day droughts form a slow phase with a slightly heavy tail. Simulation stratified by weather drawdown reduces the simulated years needed by a factor of 3 to 40. The decomposition also gives separate marginal values for storage power and storage energy. In a system held to 0.1 day per year, energy carries the value of short-duration storage, and power the value of long-duration storage. A credit matched on a count of days shifts value from energy to power. Round-trip losses lower the power credit but not the energy credit. The split between the two credits follows the season of the remaining risk, which electrified heating moves to winter in New England.
\end{abstract}


\emph{This paper is Part III of a four-part study. Parts I {[}1{]} and
II {[}2{]} are cited in the form {[}1, Sec. 8.7{]}, Part IV {[}3{]}
treats storage fleets and coupled reservoirs, and unqualified section
numbers refer to this paper.}

\hypertarget{introduction}{%
\section*{1. Introduction}}

System operators accredit storage using effective load-carrying
capability (ELCC) computed from chronological simulation and publish
credits by duration class {[}4{]}, {[}5{]}. Part I {[}1{]} shows that
for a single reservoir under reliability-greedy dispatch, expected
energy not served (EENS) and loss-of-load hours split exactly into a
power-limited term, the classical capacity-outage convolution with the
load axis shifted by the storage power rating, and an energy-limited
term, the expected regulator of the state of charge at its empty
boundary. Part II {[}2{]} finds that this boundary term accounts for 98\% of
EENS for a 4-hour reservoir on 4 years of Spanish data, and that a
credit matched on a count of days misstates it.

Two limits remain. The drawdown criterion of {[}1, Sec. 8.7{]} is
computed on the record in hand and cannot detect droughts the
record does not contain, and 4 years contain few. And Part II reports
how much firm capacity replaces a whole reservoir, not what a further
megawatt or megawatt-hour of storage is worth.
On a 76-year record the boundary term decays at a rate set by the
slowest phase of drought, which a 4-year record cannot estimate, and the
weather drawdown that identifies that phase is also the variable on
which to stratify simulation (Sections 3 and 4). The decomposition
yields separate marginal values for storage power and storage energy,
which together price an addition of any duration (Section 5), and their
split depends on the region and its load season (Section 6). Section 2
sets out the data, the designs, and an identity used throughout; Section
7 draws the implications; Appendix A gives the derivations.

\hypertarget{records-designs-and-an-identity-for-the-boundary-term}{%
\section*{2. Records, designs, and an identity for the boundary
term}\label{records-designs-and-an-identity-for-the-boundary-term}}

\hypertarget{three-weather-records-extend-the-part-ii-record}{%
\subsection*{2.1 Three weather records extend the Part II
record}\label{three-weather-records-extend-the-part-ii-record}}

The Pan-European Climatic Database (PECD 2021.3) {[}6{]} provides hourly
wind and solar capacity factors and weather-driven demand for Spain for
1982--2016, modeled for a 2025 target year. The Copernicus Climate
Change Service (C3S) climate and energy indicators {[}7{]}, derived from
the ERA5 reanalysis {[}8{]}, provide hourly wind and solar capacity
factors and temperature for January 1950 through December 2025, without
a gap, but no demand. The two reanalysis series agree closely with each
other (daily wind correlation 0.98) and only moderately with the
generation data of Part II (0.28--0.67 by year), because national
capacity factors weight all locations rather than the sites where
turbines stand, but all three show the December 2016 drought of {[}2,
Fig. 2{]}. The long records are weather-driven models of a 2025 system,
comparable with the Part II record in level and in their largest events.

\hypertarget{two-designs-supply-demand-for-19502025}{%
\subsection*{2.2 Two designs model demand for
1950--2025}\label{two-designs-supply-demand-for-19502025}}

The \emph{paired} design matches each of the seventy-five C3S renewable
winters (July--June, 1950/51--2024/25) with each of the thirty-four PECD
demand winters, giving 2,550 synthetic years. It assumes that winter demand anomalies are independent of renewable anomalies; their daily correlation in
November--February is −0.04. The \emph{chronological} design models
demand from temperature: one regression for each month and hour relates
the PECD demand anomaly to temperature, its 24- and 72-hour means, and heating and cooling degrees, explains 64\% of the winter anomaly
variance out of sample, and drives demand for all 76 years with
temperatures adjusted to the 1982--2016 climate. The paired design gives
the central estimates and the chronological run the check.\footnote{From
  December 10 to 13, 1969, wind output across Spain fell to 1--2\% of
  capacity for 4 days while cold raised demand by 1.1--2.2 GW. The
  1969/70 winter accounts for 82\% of the chronological boundary term at 24
  hours of storage, and without it the term falls from 0.75 to 0.14 GWh
  per year. The paired design gives that winter's own cold a weight of
  one in thirty-four, so it accounts for 18\% of the paired term. In
  ordinary winters cold and calm tend not to coincide (among the coldest
  10\% of winter days, 7.1\% fall among the calmest 10\%), so the paired
  design overstates risk in an ordinary winter and understates it in a
  winter like 1969/70.}

\hypertarget{system-and-calibration}{%
\subsection*{2.3 System and calibration}}

The system is that of Part II scaled to the long records: mean load 28.7
GW; wind and solar providing 90\% of load energy; twenty-six thermal
units of 1 GW with a 6\% forced-outage rate and 48-hour mean repair
time; and one 12-GW reservoir, lossless unless stated, full at the start
of each July--June year and dispatched under the reliability-greedy rule
of {[}1, Sec. 7.5{]}. Section 3 studies the system as it stands.
Sections 5 and 6 calibrate it to a loss-of-load expectation (LOLE) of
0.1 day per year by adding firm capacity, capacity available in every
hour, as marginal ELCC studies do; the firm capacity required falls from
4.3 GW with a 4-hour reservoir to 2.4 GW with a 24-hour reservoir.

\hypertarget{the-boundary-term-is-a-sum-of-episode-overshoots}{%
\subsection*{2.4 The boundary term is a sum of episode
overshoots}\label{the-boundary-term-is-a-sum-of-episode-overshoots}}

Let \(D(t)\) be the deficit, load less renewable output less available
thermal capacity, and \(b(D)\) the reservoir's request, \(D\) clipped to
\([-P,P]\). With \(Y(t)=\int_0^t b(D(u))\,du\), the drawdown of an
unlimited reservoir that starts full is \(W(t)=Y(t)-\min_{s\le t}Y(s)\).
A \emph{drawdown episode} is a maximal interval on which \(W>0\), and
its depth \(K_i\) is the largest value of \(W\) in it.

\textbf{Proposition 1.} A reservoir with energy rating \(\bar E\) that
empties at most once within each episode has empty-boundary regulator
\(L_0(T)=\sum_i (K_i-\bar E)^+\) over the episodes in \([0,T]\);
otherwise \(L_0(T)\ge\sum_i(K_i-\bar E)^+\).

Appendix A.1 gives the proof. On the 35-year PECD record the identity
holds to machine precision from 8 hours of storage and within 2.9\% at 2
hours. If episodes arrive at rate \(\nu\) per year, the boundary term is
\(\mathrm{BT}(\bar E)=\nu\,\mathbb E[(K-\bar E)^+]\), so a model of the
depth distribution gives the term at any energy rating.

\hypertarget{on-a-long-record-the-boundary-term-persists-to-about-40-hours}{%
\section*{3. On a long record the boundary term persists to about 40
hours}\label{on-a-long-record-the-boundary-term-persists-to-about-40-hours}}

\hypertarget{four-years-understate-the-energy-limited-risk}{%
\subsection*{3.1 Four years understate the energy-limited
risk}\label{four-years-understate-the-energy-limited-risk}}

On the Part II record the boundary term vanishes at 12 hours of storage.
On the 35-year PECD record it persists to about 32 hours and accounts for
59\% of EENS at 16 hours. On the paired years of 1950--2025 it persists
to about 40 hours (Table 1). Renewable winters outside 1982--2016 raise
the paired term by 37\% at 16 hours, because years with a weather-driven
drawdown deeper than 20 hours are about twice as common outside that
period. The sample of weather within a record of a given length matters
nearly as much as the length: across the eight 4-year windows of the
PECD record, EENS at 4 hours ranges from 13.1 to 74.7 GWh per year and
the 16-hour boundary term from 0 to 9.05 (Fig. 1).

\begin{table*}[!t]
\caption{Boundary term (GWh per year) by record, uncalibrated system, 12-GW
reservoir}
\centering\footnotesize
\begin{tabular}{@{}>{\raggedright\arraybackslash}p{\dimexpr 0.240\textwidth-2\tabcolsep\relax}>{\raggedleft\arraybackslash}p{\dimexpr 0.152\textwidth-2\tabcolsep\relax}>{\raggedleft\arraybackslash}p{\dimexpr 0.152\textwidth-2\tabcolsep\relax}>{\raggedleft\arraybackslash}p{\dimexpr 0.152\textwidth-2\tabcolsep\relax}>{\raggedleft\arraybackslash}p{\dimexpr 0.152\textwidth-2\tabcolsep\relax}>{\raggedleft\arraybackslash}p{\dimexpr 0.152\textwidth-2\tabcolsep\relax}@{}}
\toprule
Record & 8 h & 16 h & 24 h & 32 h & 40 h \\
\midrule
Part II, 2015--2018 & 0.66 & 0 & 0 & 0 & 0 \\
PECD, 1982--2016 & 9.75 & 1.51 & 0.10 & 0.003 & 0 \\
C3S paired, 1950--2025 & 23.1 (18.5--28.2) & 4.10 (2.72--5.66) & 0.87 (0.46--1.34) & 0.14 (0.03--0.27) & 0.013 (0--0.04) \\
C3S chronological, 1950--2025 & 17.4 (10.5--26.1) & 3.16 (0.83--7.06) & 0.75 (0.05--2.04) & 0.13 (0--0.38) & 0.007 (0--0.02) \\
\bottomrule
\end{tabular}
\par\smallskip\parbox{\textwidth}{\footnotesize 95\% intervals from bootstrap resamples of the seventy-five renewable
winters. Part II and PECD rows: 200 outage histories; paired row: one
per paired year; chronological row: 200 per winter.}
\end{table*}

\begin{figure*}[!t]
\centering
\includegraphics[width=\textwidth]{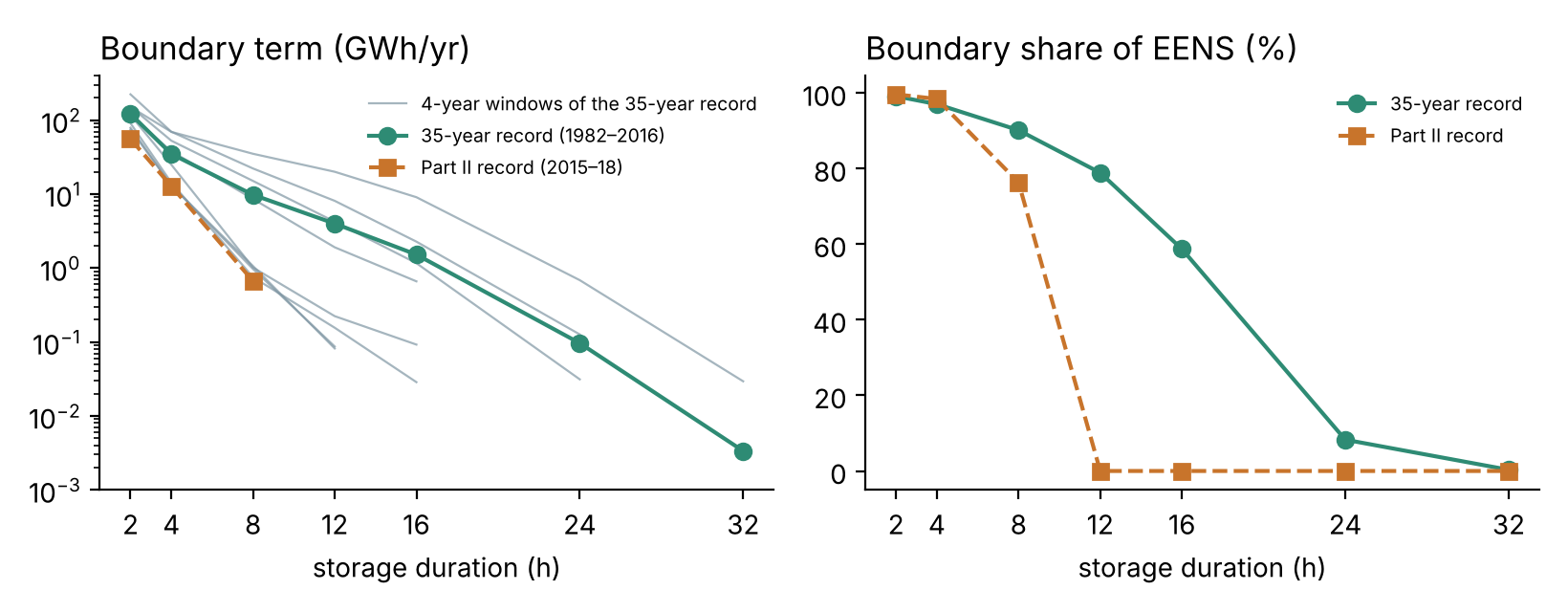}
\caption{Boundary term by storage duration on the Part II record, on the 35-year PECD record, and on each of its 4-year windows (left, logarithmic scale),
and its share of EENS (right).}
\end{figure*}

\hypertarget{multi-day-droughts-form-a-second-slower-phase}{%
\subsection*{3.2 Multi-day droughts form a second, slower
phase}\label{multi-day-droughts-form-a-second-slower-phase}}

For a short-memory deficit process, the large-deviation result for fluid
buffers {[}9{]}--{[}11{]} gives
\(\Pr\{K>\bar E\}\approx C e^{-\theta^*\bar E}\), with \(\theta^*\) the
positive root of the long-run cumulant-generating function of \(Y\); for
the two-regime reservoir of {[}1, Appendix A{]} it is the decay rate of
the boundary term. On these records the root is not a usable estimator:
estimated from blocks of 1 to 7 days it ranges from 0.49 to 11.2 per
hour of storage power, or does not exist. A peaks-over-threshold
estimate {[}12{]} is stable but falls from 0.69 to 0.29 as the threshold
rises from 2 to 6 hours, and the depth distribution bends near 5 hours
(Fig. 2). The 4-year record gives 0.67--0.83 at every threshold;
extrapolated from 8 to 16 hours, that rate predicts a 16-hour term of
0.1--0.5\% of the 8-hour term, against 16\% on the 35-year record.

\begin{figure}[!t]
\centering
\includegraphics[width=\columnwidth]{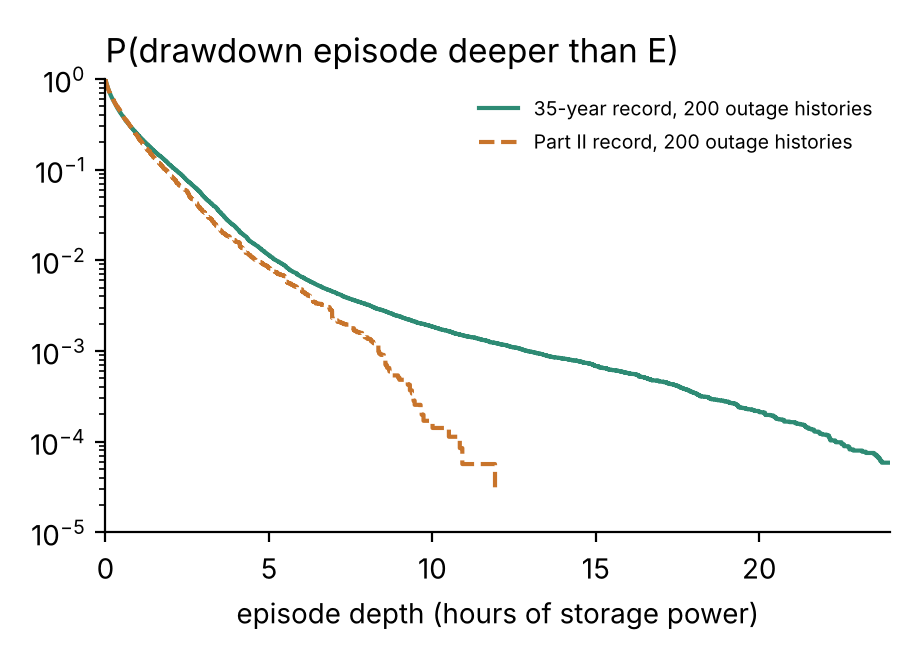}
\caption{Share of drawdown episodes deeper than a given depth, pooled over 200
outage histories (logarithmic scale).}
\end{figure}

A mixture of two exponential phases describes the bend. Fitted by
maximum likelihood to about 103,000 episodes deeper than 1 hour, it
assigns 96.5\% of episodes to a fast phase with rate \(\theta_f=0.83\)
per hour and 3.5\% to a slow phase with \(\theta_s=0.19\). With
Proposition 1,

\[\mathrm{BT}(\bar E)=\nu\sum_{j\in\{f,s\}} w_j\,\frac{e^{-\theta_j(\bar E-u)}}{\theta_j},\]

\[\bar E_c=u+\frac{1}{\theta_f-\theta_s}\ln\frac{w_f\theta_s}{w_s\theta_f},\]

with \(u\) the threshold and \(\bar E_c\approx3.9\) hours the duration
at which the two phases contribute equally. Beyond it the slow phase of
multi-day droughts carries the boundary term. Fitted to each 4-year
window, the mixture recovers a slow phase (rate 0.13--0.27) only in the
four windows that contain a multi-day drought; in the others it predicts
a 16-hour term 30 to more than 200 times too small, with nothing in the
fit to show that a phase is missing. On the paired years the slow phase
is itself slightly heavy-tailed: a generalized Pareto fit above 8 hours
has shape 0.09 (95\% interval 0.035--0.14), so its local decay rate
falls from about 0.26 per hour near 8 hours to 0.18 near 28 hours.

\hypertarget{the-boundary-term-carries-the-sampling-variance-and-the-weather-drawdown-is-the-stratifier}{%
\subsection*{3.3 The boundary term carries the sampling variance, and the
weather drawdown is the
stratifier}\label{the-boundary-term-carries-the-sampling-variance-and-the-weather-drawdown-is-the-stratifier}}

Part I proposes computing the power-limited term exactly and confining
simulation to the boundary term, and leaves open whether the saving
repays the quadrature {[}1, Sec. 8.6{]}. At the calibrated systems of
Section 5, the boundary term carries most of the variance of annual
unserved energy only when it carries most of the mean (Table 2): at 4
hours, computing the power-limited term exactly saves 6\% of the
simulated years; at 24 hours it saves 74\%. The larger gain comes from
the weather. The weather-driven drawdown of a paired year, a one-pass
statistic computed before any adequacy simulation, sorts years by their
boundary term: at 4 hours the term averages 0.07 GWh in the 56\% of years with a drawdown of less than 6 hours and 12.3 GWh in the 6\% at 14 hours
or more. Allocating outage histories across strata of that drawdown cuts
the years needed by a further factor of 3 to 11. Oversampling drought
winters is the practical form of the importance sampling Part I
proposes.

\begin{table*}[!t]
\caption{Simulated years needed for a 10\% relative standard error in EENS,
systems calibrated to 0.1 day per year}
\centering\footnotesize
\begin{tabular}{@{}>{\raggedright\arraybackslash}p{\dimexpr 0.240\textwidth-2\tabcolsep\relax}>{\raggedleft\arraybackslash}p{\dimexpr 0.127\textwidth-2\tabcolsep\relax}>{\raggedleft\arraybackslash}p{\dimexpr 0.127\textwidth-2\tabcolsep\relax}>{\raggedleft\arraybackslash}p{\dimexpr 0.127\textwidth-2\tabcolsep\relax}>{\raggedleft\arraybackslash}p{\dimexpr 0.127\textwidth-2\tabcolsep\relax}>{\raggedleft\arraybackslash}p{\dimexpr 0.127\textwidth-2\tabcolsep\relax}>{\raggedleft\arraybackslash}p{\dimexpr 0.127\textwidth-2\tabcolsep\relax}@{}}
\toprule
Reservoir (h) & EENS (GWh/yr) & Boundary share of EENS & Power-limited share of variance & Plain simulation & Power-limited term exact & Also stratified \\
\midrule
4 & 1.41 & 97\% & 0.3\% & 3,200 & 3,000 & 940 \\
12 & 0.62 & 65\% & 5\% & 9,400 & 7,300 & 1,600 \\
24 & 0.25 & 3\% & 58\% & 5,300 & 1,400 & 130 \\
\bottomrule
\end{tabular}
\par\smallskip\parbox{\textwidth}{\footnotesize Paired years, each with one outage history. Stratified: four strata of
the weather-driven drawdown at expected thermal availability (less than 6, 6--10, 10--14, and 14 or more hours), with Neyman allocation.}
\end{table*}

\hypertarget{persistence-enters-through-the-slow-phase-not-long-memory}{%
\section*{4. Persistence enters through the slow phase, not long
memory}\label{persistence-enters-through-the-slow-phase-not-long-memory}}

Runs of days with renewable output less than half its mean follow the
geometric distribution of a two-regime Markov model out to 5 days; runs
of 7 days or more occur 1.7 times as often as the fit predicts, and
episodes of 48 hours or more 12 times as often as an exponential
with the same mean. Weather with long memory would make the drawdown
tail fall as \(\exp(-c\bar E^{\,2-2H})\) {[}13{]}, but the Hurst
exponent {[}14{]} of the daily storage request is only 0.57--0.61 at
scales of 30 days to 4 years {[}15{]}, at or just beyond the upper end
of the 95\% ranges of short-memory series with the same day-to-day
correlation. The heavy multi-day tail matters for storage of 2 to 40
hours, and long memory does not. A mixture of exponentials is a
phase-type distribution, so the slow phase enlarges the generator of the
Markov-modulated fluid model of {[}1, Sec. 7.2{]} by one state and the
solutions of {[}1, Sec. 8.4{]} apply.

Temperature acts through demand. Moving the record to the 2025 climate
lowers the chronological boundary term by 24\% at 8 hours and 31\% at 16
hours; raw temperatures raise it by 26\% and 44\%. The climate to which
temperatures are adjusted should accompany every reported value. The
regression understates demand extremes, so chronological values beyond
about 20 hours are likely low.

\hypertarget{a-two-part-capacity-credit}{%
\section*{5. A two-part capacity
credit}\label{a-two-part-capacity-credit}}

\hypertarget{the-decomposition-yields-separate-marginal-values}{%
\subsection*{5.1 The decomposition yields separate marginal
values}\label{the-decomposition-yields-separate-marginal-values}}

The \emph{capacity
credit} of a storage addition is the firm capacity that would reduce
EENS by as much as the addition does. The \emph{power credit} \(c_P\) is
the capacity credit per added gigawatt of storage power with the energy
rating fixed, and the \emph{energy credit} \(c_E\) the capacity credit
per added gigawatt-hour with the power rating fixed:

\[c_P=\frac{\partial\,\mathrm{EENS}/\partial P}{\partial\,\mathrm{EENS}/\partial F},\qquad c_E=\frac{\partial\,\mathrm{EENS}/\partial\bar E}{\partial\,\mathrm{EENS}/\partial F},\]

with \(F\) firm capacity. At the margin an addition of power \(p\) and
energy \(e\) earns \(p\,c_P+e\,c_E\), so two prices give the capacity
credit of an addition of any duration.

\textbf{Proposition 2.} For a reservoir under reliability-greedy
dispatch, starting full, with or without round-trip losses,
\(-\partial\,\mathrm{EENS}/\partial\bar E=\mathbb E[N_E]\), where
\(N_E\) is the number of cycles per year in which the reservoir falls
from full to empty and then leaves load unserved before it refills.

An added unit of energy stays in the reservoir until a refill absorbs it
or an emptying spends it on one more unit of load (Appendix A.2). The
derivatives in \(P\) and \(F\) follow from infinitesimal perturbation
analysis {[}16{]}, {[}17{]}, which carries the derivative of the state
of charge through the simulation and agrees with central finite differences to within 5\%. LOLE counts days and has no pathwise derivative,
so its credits are finite differences. Credits are computed on the
paired years with ten outage histories each (25,500 years), averaged
over ±0.1 GW of firm capacity around the calibrated point, with 95\%
intervals from 2,000 resamples of the renewable winters {[}18{]}, the
system recalibrated in each.

\hypertarget{energy-carries-the-value-of-short-storage-and-power-the-value-of-long-storage}{%
\subsection*{5.2 Energy carries the value of short storage and power the
value of long
storage}\label{energy-carries-the-value-of-short-storage-and-power-the-value-of-long-storage}}

Measured against EENS, a 4-hour reservoir gives added power no value and
added energy 0.052 GW of firm capacity per GWh; a 24-hour reservoir
gives power 0.87 GW per GW and energy 0.0018 GW per GWh (Table 3, Fig.
3). A short reservoir fails when it is empty, so added energy relieves
every cycle that ends empty and added power only empties it sooner. A
long reservoir rarely empties (0.0004 cycles per year at 24 hours), and
its remaining shortfall comes in hours when the deficit exceeds 12 GW,
which only power relieves. For 1-GW additions of 2 to 16 hours, the
two-price formula matches direct simulation to within 0.05 GW in fifteen of
twenty cases (Table 4); a 1-GW, 4-hour addition to an 8-hour reservoir,
for example, earns \(0.049+4\times0.0234=0.14\) GW. The largest gap
arises when a 16-hour addition raises a 4-hour reservoir's energy by a
third, beyond the range where a derivative applies.

\begin{table*}[!t]
\caption{Marginal credits at a system calibrated to 0.1 day per year (95\%
intervals)}
\centering\footnotesize
\begin{tabular}{@{}>{\raggedright\arraybackslash}p{\dimexpr 0.240\textwidth-2\tabcolsep\relax}>{\raggedleft\arraybackslash}p{\dimexpr 0.127\textwidth-2\tabcolsep\relax}>{\raggedleft\arraybackslash}p{\dimexpr 0.127\textwidth-2\tabcolsep\relax}>{\raggedleft\arraybackslash}p{\dimexpr 0.127\textwidth-2\tabcolsep\relax}>{\raggedleft\arraybackslash}p{\dimexpr 0.127\textwidth-2\tabcolsep\relax}>{\raggedleft\arraybackslash}p{\dimexpr 0.127\textwidth-2\tabcolsep\relax}>{\raggedleft\arraybackslash}p{\dimexpr 0.127\textwidth-2\tabcolsep\relax}@{}}
\toprule
Reservoir (h) & Firm added (GW) & Emptying cycles per year & Power, EENS (GW/GW) & Energy, EENS (GW/GWh) & Power, LOLE & Energy, LOLE \\
\midrule
4 & 4.29 & 0.0805 & 0.000 & 0.0524 (0.0478--0.0578) & 0.01 & 0.0851 \\
8 & 2.85 & 0.0363 & 0.049 (0.037--0.065) & 0.0234 (0.0221--0.0248) & 0.51 & 0.0122 \\
12 & 2.49 & 0.0120 & 0.189 (0.138--0.257) & 0.0152 (0.0140--0.0163) & 0.82 & 0.0033 \\
16 & 2.41 & 0.0037 & 0.447 (0.317--0.606) & 0.0090 (0.0067--0.0108) & 0.93 & 0.0012 \\
24 & 2.37 & 0.0004 & 0.867 (0.767--0.960) & 0.0018 (0.0005--0.0030) & 0.99 & 0.0002 \\
\bottomrule
\end{tabular}
\par\smallskip\parbox{\textwidth}{\footnotesize Paired years, ten outage histories each. LOLE credits by finite
differences (steps 0.4 GW and 1.6 GWh).}
\end{table*}

\begin{figure*}[!t]
\centering
\includegraphics[width=\textwidth]{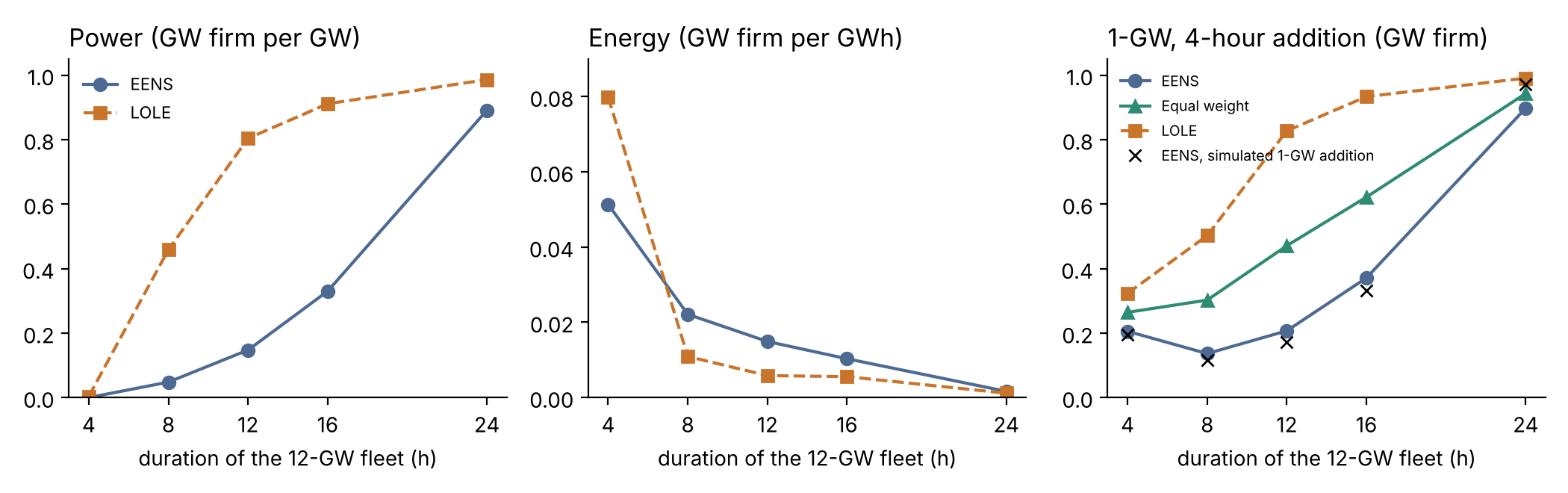}
\caption{Power credit (left) and energy credit (center) by reservoir duration
under EENS and LOLE, with 95\% intervals; capacity credit of a 1-GW,
4-hour addition under EENS, LOLE, and an equal weighting (right).}
\end{figure*}

\begin{table}[!t]
\caption{Capacity credit of a 1-GW addition (GW of firm capacity), two-price
formula / direct simulation, EENS}
\centering\footnotesize
\begin{tabular}{@{}>{\raggedright\arraybackslash}p{\dimexpr 0.340\columnwidth-2\tabcolsep\relax}>{\raggedleft\arraybackslash}p{\dimexpr 0.165\columnwidth-2\tabcolsep\relax}>{\raggedleft\arraybackslash}p{\dimexpr 0.165\columnwidth-2\tabcolsep\relax}>{\raggedleft\arraybackslash}p{\dimexpr 0.165\columnwidth-2\tabcolsep\relax}>{\raggedleft\arraybackslash}p{\dimexpr 0.165\columnwidth-2\tabcolsep\relax}@{}}
\toprule
Reservoir (h) & 2-h addition & 4-h addition & 8-h addition & 16-h addition \\
\midrule
4 & 0.10 / 0.10 & 0.21 / 0.19 & 0.41 / 0.37 & 0.82 / 0.67 \\
8 & 0.09 / 0.07 & 0.14 / 0.12 & 0.22 / 0.20 & 0.40 / 0.37 \\
12 & 0.18 / 0.14 & 0.21 / 0.17 & 0.27 / 0.24 & 0.39 / 0.38 \\
16 & 0.35 / 0.30 & 0.37 / 0.33 & 0.41 / 0.39 & 0.49 / 0.48 \\
24 & 0.89 / 0.95 & 0.90 / 0.97 & 0.90 / 0.99 & 0.92 / 1.00 \\
\bottomrule
\end{tabular}
\par\smallskip\parbox{\columnwidth}{\footnotesize One outage history per paired year; formula and simulation share the
sample.}
\end{table}

\hypertarget{the-metric-the-calibration-and-losses-move-the-power-credit}{%
\subsection*{5.3 The metric, the calibration, and losses move the power
credit}\label{the-metric-the-calibration-and-losses-move-the-power-credit}}

A credit matched on LOLE ignores depth. Added power removes shallow
loss-of-load days, so for reservoirs of 8 to 16 hours LOLE values power
2 to 10 times as highly as EENS does and energy one-eighth to one-half
as highly. A weighted metric \(\mathrm{EENS}+\lambda\,\mathrm{LOLE}\)
spans the two extreme shapes of interruption cost, per event and per
unit of energy, between which customer damage functions lie {[}19{]};
for an 8-hour reservoir the choice of weight moves the capacity credit
of a 1-GW, 4-hour addition from 0.14 to 0.56 GW.

The energy credit is precise, within about 10\% for 4 to 12 hours. The
power credit is not: its intervals at 12 and 16 hours run about 30\% on either side, because its denominator jumps whenever an episode just
reaches empty, and leaving out the 1969/70 winter alone moves the
16-hour value by 0.055. It also depends on how the system meets the
standard. Reaching 0.1 day per year by scaling load, as PJM does
{[}4{]}, rather than adding firm capacity lowers the power credit by
31\%--45\% from 8 to 16 hours, and calibrating to the Australian
unserved-energy standard of 0.002\% of load energy {[}20{]} lowers it by
40\%--63\% (Table 5). Bootstrapped on common resamples, every one of
these ratios has a 95\% interval that excludes 1 from 8 to 24 hours,
while the energy credit from 4 to 12 hours moves by at most 10\%. A
market that adopts the power credit must fix the calibration method in
its rules.

\begin{table*}[!t]
\caption{EENS credits at three operating points that meet a standard}
\centering\footnotesize
\begin{tabular}{@{}>{\raggedright\arraybackslash}p{\dimexpr 0.240\textwidth-2\tabcolsep\relax}>{\raggedleft\arraybackslash}p{\dimexpr 0.127\textwidth-2\tabcolsep\relax}>{\raggedleft\arraybackslash}p{\dimexpr 0.127\textwidth-2\tabcolsep\relax}>{\raggedleft\arraybackslash}p{\dimexpr 0.127\textwidth-2\tabcolsep\relax}>{\raggedleft\arraybackslash}p{\dimexpr 0.127\textwidth-2\tabcolsep\relax}>{\raggedleft\arraybackslash}p{\dimexpr 0.127\textwidth-2\tabcolsep\relax}>{\raggedleft\arraybackslash}p{\dimexpr 0.127\textwidth-2\tabcolsep\relax}@{}}
\toprule
Reservoir (h) & Power: firm capacity & Power: load scaling & Power: unserved-energy standard & Energy: firm capacity & Energy: load scaling & Energy: unserved-energy standard \\
\midrule
4 & 0.000 & 0.000 & 0.000 & 0.0524 & 0.0476 & 0.0480 \\
8 & 0.049 & 0.027 & 0.030 & 0.0234 & 0.0230 & 0.0221 \\
12 & 0.189 & 0.118 & 0.084 & 0.0152 & 0.0160 & 0.0159 \\
16 & 0.447 & 0.309 & 0.165 & 0.0090 & 0.0109 & 0.0119 \\
24 & 0.867 & 0.816 & 0.386 & 0.0018 & 0.0025 & 0.0063 \\
\bottomrule
\end{tabular}
\par\smallskip\parbox{\textwidth}{\footnotesize Power in GW of firm capacity per GW; energy per GWh. First two columns
of each group: 0.1 day per year met by adding firm capacity or by
scaling load. Unserved-energy standard: 0.002\% of annual load energy,
met with firm capacity (LOLE 0.29 to 0.98 day per year).}
\end{table*}

Round-trip losses lower the power credit, not the energy credit. At 85\%
efficiency, on common outage draws, the power credit falls 23\% at 8
hours, 18\% at 12 hours, and 12\% at 16 hours, while the energy credit
changes by −6\% to +12\%. A lossy reservoir refills more slowly and
empties more often (0.0147 cycles per year at 12 hours, against 0.0122),
and Proposition 2 still values each added gigawatt-hour at that
frequency.

\hypertarget{with-a-day-ahead-forecast-arbitrage-dispatch-matches-reliability-greedy-dispatch}{%
\subsection*{5.4 With a day-ahead forecast, arbitrage dispatch matches
reliability-greedy
dispatch}\label{with-a-day-ahead-forecast-arbitrage-dispatch-matches-reliability-greedy-dispatch}}

Reliability-greedy dispatch gives the optimistic bound {[}1, Sec.
7.5{]}; a reservoir run for arbitrage may enter a scarcity event partly
discharged {[}21{]}. Under an arbitrage rule that holds the reservoir at
half its energy and refills it only when a deficit is forecast within
\(H\) hours, with perfect forecasts of load and renewable output, EENS
without a forecast rises by a factor of 7.5 for a 4-hour reservoir and
6.1 for a 12-hour one. A 6-hour horizon leaves EENS 2\% and 70\%
higher, respectively, and halves the 12-hour power credit. With a horizon of 24 hours or more, every metric and credit equals its reliability-greedy value,
because a day of charging refills the reservoir before the deficit
arrives.

\hypertarget{the-split-depends-on-the-region-and-its-load-season}{%
\section*{6. The split depends on the region and its load
season}\label{the-split-depends-on-the-region-and-its-load-season}}

The same calculation runs on ISO New England, using Pacific Northwest National Laboratory (PNNL) hourly wind, solar, and load for 1980--2019
{[}22{]}, with load normalized to 2019 (mean 16.4 GW) and all capacities
scaled to Spain's design. An offshore case takes 75\% of wind energy
from four ERA5 points in the lease areas through a 15-MW reference
turbine (net capacity factor 47\%, consistent with {[}23{]}); an
electrified-heating case adds heat-pump load driven by
population-weighted temperature, sized so the median winter peak exceeds
the summer peak by 15\%; a fourth combines the two.

\begin{table*}[!t]
\caption{Marginal credits at a system calibrated to 0.1 day per year, paired
years (95\% intervals)}
\centering\footnotesize
\begin{tabular}{@{}>{\raggedright\arraybackslash}p{\dimexpr 0.240\textwidth-2\tabcolsep\relax}>{\raggedleft\arraybackslash}p{\dimexpr 0.109\textwidth-2\tabcolsep\relax}>{\raggedleft\arraybackslash}p{\dimexpr 0.109\textwidth-2\tabcolsep\relax}>{\raggedleft\arraybackslash}p{\dimexpr 0.109\textwidth-2\tabcolsep\relax}>{\raggedleft\arraybackslash}p{\dimexpr 0.109\textwidth-2\tabcolsep\relax}>{\raggedleft\arraybackslash}p{\dimexpr 0.109\textwidth-2\tabcolsep\relax}>{\raggedleft\arraybackslash}p{\dimexpr 0.109\textwidth-2\tabcolsep\relax}>{\raggedleft\arraybackslash}p{\dimexpr 0.109\textwidth-2\tabcolsep\relax}@{}}
\toprule
Case & Firm added (\% of mean load) & Winter share of unserved energy & Power, 8 h & Power, 16 h & Power, 24 h & Energy, 8 h & Energy, 24 h \\
\midrule
Spain & 8--15 & --- & 0.05 (0.04--0.07) & 0.45 (0.32--0.61) & 0.87 (0.77--0.96) & 0.023 (0.022--0.025) & 0.002 (0.001--0.003) \\
New England, onshore & 35--42 & 0\% & 0.19 (0.12--0.30) & 0.77 (0.65--0.91) & 1.00 & 0.025 (0.021--0.028) & 0 \\
New England, offshore & 38--43 & 0\% & 0.47 (0.35--0.63) & 0.97 (0.92--1.00) & 1.00 & 0.019 (0.015--0.022) & 0 \\
New England, electrified & 37--53 & 94\% & 0.02 (0.01--0.03) & 0.20 (0.13--0.33) & 0.50 (0.35--0.74) & 0.039 (0.036--0.042) & 0.011 (0.005--0.014) \\
New England, electrified and offshore & 44--58 & 97\% & 0.03 (0.02--0.05) & 0.41 (0.27--0.64) & 0.75 (0.61--0.93) & 0.044 (0.039--0.049) & 0.005 (0.001--0.008) \\
\bottomrule
\end{tabular}
\par\smallskip\parbox{\textwidth}{\footnotesize EENS credits; power in GW of firm capacity per GW, energy per GWh. Firm
capacity across reservoirs of 4 to 24 hours. Winter share:
December--February, 8-hour reservoir, chronological record.}
\end{table*}

Built to Spain's design, New England is short in summer: July load is
1.17 times mean load and July wind and solar provide 0.65 of it, and
reaching the standard takes firm capacity of 35\%--42\% of mean load
(Table 6). With onshore or offshore wind its remaining risk is a summer
peak that power covers once the reservoir lasts 12 to 16 hours.
Electrified heating moves 83\%--97\% of the remaining unserved energy
into December--February; a cold spell lasts days and heat pumps lose
efficiency as it deepens, so energy keeps its value at long durations
(0.011 GW per GWh at 24 hours, against 0.002 in Spain). The same region
and renewable shares thus give power credits that differ by a factor of
4 or more at 8 to 16 hours, according to whether load peaks in summer
or winter. Starting storage full on January 1 instead of July 1 changes
these results by 6\% or less, and the chronological record is milder
than the paired years in every case.

\hypertarget{implications}{%
\section*{7. Implications}}

\emph{The record must contain the slow phase.} A fit to a short record
extends the screen of {[}1, Sec. 8.6{]} only if the record contains a
multi-day drought, and nothing in the fit reveals the omission.
Multi-decade reanalysis records should replace short operational records
for the energy-limited term, with the climate adjustment reported and
intervals from resampling whole winters, and simulation should be
stratified on the weather drawdown.

\emph{Two products, priced at the margin.} The power and energy credits
support a two-dimensional obligation, in gigawatts and gigawatt-hours,
cleared against prices recomputed for each delivery period like any
marginal ELCC. Three choices belong in market rules rather than in the
model: the reliability metric, because a count of days moves value from
energy to power; the calibration method, because the power credit
depends on it; and the region and season, because the prices do not
carry over from one region or season to another. Duration-class tables can be read off the two prices.

The analysis is single-area; the Spanish temperature model rests on an
area average, and the New England heat-pump and offshore series are
stylized conversions of reanalysis data. Part IV {[}3{]} extends the
analysis to fleets of storage units, seasonal storage, and fuel inventory.

\hypertarget{conclusion}{%
\section*{8. Conclusion}}

The boundary term of Part I is a sum of drawdown overshoots, and its
marginal value in energy is the frequency of droughts deeper than the
reservoir. On 76 years of Spanish weather it extends to about 40 hours
of storage, because multi-day droughts form a slow phase that a 4-year
record does not identify, and the same weather drawdown is the variable
on which to stratify simulation. The decomposition prices power and
energy separately. Energy carries the value of short storage and power
the value of long storage. The metric, the calibration, and round-trip losses move the power credit while the energy credit holds. A day-ahead
forecast makes arbitrage dispatch as reliable as reliability-greedy
dispatch, and the split follows the season of the remaining risk.

\hypertarget{appendix-a.-derivations}{%
\section*{Appendix A. Derivations}}

\hypertarget{a.1-proof-of-proposition-1}{%
\subsection*{A.1 Proof of Proposition
1}\label{a.1-proof-of-proposition-1}}

Let the reservoir start full. Until it first empties within an episode,
\(x(t)=\bar E-W(t)\), because both reservoirs face the same request and
neither has reached a boundary the other has not. If \(K_i\le\bar E\) it
never empties. Otherwise it empties when \(W\) reaches \(\bar E\), and
while empty each further unit of request goes unserved, so \(L_0\) rises
with \(W\) until \(W\) reaches \(K_i\). If it does not empty again
before \(W\) returns to zero, its regulator over the episode is
\(K_i-\bar E\). At the episode's end the unlimited reservoir is full and
the finite one, holding at least \(\bar E-W\), is full as well. Summing
over episodes gives the identity; a second emptying adds to \(L_0\)
without changing \(K_i\), which gives the inequality.

\hypertarget{a.2-pathwise-derivatives-and-proposition-2}{%
\subsection*{A.2 Pathwise derivatives and Proposition
2}\label{a.2-pathwise-derivatives-and-proposition-2}}

With \(D_t^\pm\) the positive and negative parts of the deficit and
charging efficiency \(\eta\), dispatch is
\(\delta_t=\min(D_t^+,P,x_t)\),
\(\gamma_t=\min(D_t^-,P,(\bar E-x_t)/\eta)\),
\(x_{t+1}=x_t-\delta_t+\eta\gamma_t\) and \(u_t=D_t^+-\delta_t\). For
\(\vartheta\in\{P,\bar E,F\}\) let
\(g_t=\partial x_t/\partial\vartheta\), with
\(g_0=\mathbf 1\{\vartheta=\bar E\}\). Away from ties,
\(\partial\delta_t/\partial\vartheta\) equals
\(\partial D_t^+/\partial\vartheta\), \(\mathbf 1\{\vartheta=P\}\) or
\(g_t\) according to which term attains the minimum, and
\(\partial\gamma_t/\partial\vartheta\) equals
\(\partial D_t^-/\partial\vartheta\), \(\mathbf 1\{\vartheta=P\}\) or
\((\mathbf 1\{\vartheta=\bar E\}-g_t)/\eta\). Then
\(g_{t+1}=g_t-\partial\delta_t/\partial\vartheta+\eta\,\partial\gamma_t/\partial\vartheta\)
and
\(\partial U/\partial\vartheta=\sum_t(\partial D_t^+/\partial\vartheta-\partial\delta_t/\partial\vartheta)\);
the estimator is unbiased where the sample path is continuous in
\(\vartheta\), as for EENS {[}17{]}.

For \(\vartheta=\bar E\): \(g_t=1\) while full; a charge that fills the
reservoir resets \(g\) to 1, and other charges and discharges limited by
the deficit or the power rating leave it unchanged. A discharge limited
by the state of charge empties the reservoir with \(D_t>x_t\), so load
goes unserved, \(\partial u_t/\partial\bar E=-g_t\), and \(g_{t+1}=0\).
Each emptying after a refill therefore contributes \(-1\), which proves
Proposition 2; the argument does not use \(\eta\).

\hypertarget{acknowledgment}{%
\section*{Acknowledgment}}

The author used a large language model (Anthropic Claude) to assist with
data processing, simulation code, reformatting to IEEE style, language
editing, and drafting connective and framing text. All technical
results, derivations, and conclusions are the author's own and were
verified by the author.

\hypertarget{data-and-code-availability}{%
\section*{Data and code availability}}

The PECD {[}6{]}, C3S {[}7{]}, ERA5 {[}8{]}, and PNNL {[}22{]} data are
openly published. The code that reproduces every number and figure, with
its random seeds, accompanies the paper as supplementary material.

\end{document}